\documentclass[11pt,a4paper]{article}
\usepackage{amsmath,amssymb}
\usepackage[authoryear,longnamesfirst]{natbib}
\usepackage{graphicx}
\usepackage{mathtools}
\usepackage{float}

\usepackage[T1]{fontenc}
\usepackage{tikz}
\usepackage{subcaption}
\usetikzlibrary{calc,fit, backgrounds}

\definecolor{hstruct}{RGB}{0,72,140}     
\definecolor{hmodel}{RGB}{176,28,28}     
\definecolor{hline}{gray}{0.20}          
\definecolor{hbox}{gray}{0.25}           

\newcommand{\hfont}{\fontfamily{phv}\selectfont}
\newcommand{\hasserow}{1.15cm}
\newcommand{\hassecol}{1cm}

\tikzset{
  hasse/.style={x=\hassecol, y=-\hasserow, line cap=round, line join=round},
  fac/.style={font=\hfont\normalsize, inner xsep=1.5pt, inner ysep=2pt,
              text height=1.7ex, text depth=0.55ex, anchor=center},
  sdf/.style={font=\hfont\fontsize{8.5}{9}\selectfont, text=hstruct,
              inner sep=0pt, anchor=south west},
  mdf/.style={font=\hfont\fontsize{8.5}{9}\selectfont, text=hmodel,
              inner sep=0pt, anchor=north west},
  edge/.style={line width=0.6pt, draw=hline},
  cbox/.style={draw=hbox, densely dashed, line width=0.5pt},
  rbox/.style={draw=hbox, line width=0.7pt, rounded corners=4pt,
               inner sep=3pt},
  fbox/.style={draw=hbox, line width=0.7pt, rounded corners=3pt, inner xsep=4pt, inner ysep=3.5pt},
}

\newcommand{\fac}[6][]{%
  \node[fac,#1] (#2) at (#3) {#4};%
  \if\relax\detokenize{#5}\relax\else
    \node[sdf] (#2-s) at ([xshift=-0.6pt,yshift=-5.7pt]#2.north east) {[#5]};\fi
  \if\relax\detokenize{#6}\relax\else
    \node[mdf] (#2-m) at ([xshift=-0.6pt,yshift=4.9pt]#2.south east) {(#6)};\fi}
\newcommand{\boxs}[2]{\node[sdf] at ([xshift=1pt,yshift=-1.5pt]#1.north east) {[#2]};}
\newcommand{\boxm}[2]{\node[mdf] at ([xshift=1pt,yshift=0.5pt]#1.south east) {(#2)};}

\usepackage[margin=2.5cm]{geometry}
\usepackage{lmodern}  
\usepackage{authblk}
\usepackage[colorlinks=true,allcolors=black]{hyperref}  
\usepackage{doi}

\title{Using Hasse diagrams to visualise the statistical model}

\author[1]{Hans-Michael Kaltenbach\thanks{Corresponding authors: \texttt{michael.kaltenbach@bsse.ethz.ch}, \texttt{damianosm@cing.ac.cy}, \texttt{simon.t.bate@gsk.com}}}
\author[2]{Damianos Michaelides\protect\footnotemark[1]}
\author[3]{Simon T. Bate\protect\footnotemark[1]}
\affil[1]{Department of Biosystems Science and Engineering, ETH Zurich, Basel, Switzerland}
\affil[2]{Department of Biostatistics, The Cyprus Institute of Neurology and Genetics, Nicosia, Cyprus}
\affil[3]{CMC Statistical Sciences, GlaxoSmithKline, Stevenage, United Kingdom}

\date{}

\begin{document}

\maketitle

\begin{abstract}
 The benefits of using a Hasse diagram to visualise an experimental design are well established. They provide information about the structure of the design, how factors are related to each other and can be used to describe the randomisation. When all factors are categorical they can also be used to assess the power of the subsequent statistical analysis due to the 1:1 correspondence between the number of levels of each categorical factor and the number of parameters required to estimate the corresponding statistical model term.  In this paper we shall extend the use of Hasse diagrams to generate visualisations of statistical models that include categorical factors, continuous factors and linear predictors, for example higher order polynomials, and covariates. This increases the applicability of Hasse diagrams as many real-world practical examples involve both continuous and categorical statistical model terms. 
\end{abstract}

\noindent\textbf{Keywords:} Hasse diagram; Experimental design; Statistical model; Treatment Structure; Unit Structure; Layout Structure

\section{Introduction}
\label{introduction}

Scientists are now routinely using complex experimental designs in their research as a framework for maximising the information gained from their experimental resources. Many experimental designs are built from standard designs such as hierarchical nested designs, full or fractional factorial designs, split-plot designs and crossover designs \citep{bate2014design,montgomery2009design,jones2009splitplot,goos2011optimal,box2005experimenters,mead2003methods,jones2015crossover}. Concurrently, the advent of powerful statistical software allows scientists to fit complex linear models with relative ease. However, constructing a linear model that is appropriate when using a complex experimental design can be challenging. Indeed, scientists may be unaware of the complexity that such designs introduce into the statistical analysis of the resulting data, and failure to account for blocking structures or to correctly identify the experimental units can lead to inappropriate analyses.

An experimental design can be understood via its treatment and unit factors and their relations~\citep{bailey2008design}. Factors are either nested, crossed or partially crossed and these relationships can be visualised using Hasse diagrams \citep{lohr1995hasse,bailey2001semilatin,tjur1984analysis,bailey2008design, brien2009formulating,goos2012general}. Hasse diagrams can be used at different stages of an experiment to help scientists and statisticians understand the structure of a design and hence aid construction of an appropriate linear (mixed) model. First, Hasse diagrams allow users to focus on the relevant factors and their relationships during the design phase, rather than relying on existing and tabulated standard designs that might not adequately embody the experimental setup~\citep{bailey2008design,kaltenbach2026statistical}. Secondly, Hasse diagrams can be algorithmically constructed from an experimental design table with or without data~\citep{bate2016identifying,bate2016using}. This visualises the actual experimental design and when all factors are categorical can be used to identify an appropriate linear model for the statistical analysis. Finally, Hasse diagrams can visualise the results of an analysis by showing the relative importance of individual experimental factors once the data are available~\citep{bailey2020visual}. 

Historically, Hasse diagrams are closely connected to analysis of variance type inference methods. Consequently, they are usually generated to visualise the structure of the experimental design when all the factors are considered categorical. Meanwhile, many experimental situations require more general linear models, mixing categorical and continuous factors within the same model. As a result Hasse diagrams are used primarily to visualize the structure of the design rather than the final statistical model. For example, Hasse diagrams are not used for problems with continuous treatment factors, such as regression models, or response surface methods. Hasse diagrams are also not applied when statistical models involve continuous unit factors such as baseline values of response factors, concomitant measurements, or covariates. However, both continuous treatment and unit factors are ubiquitous, e.g., in the biological and medical sciences and these shortcomings thus limit the applicability of Hasse diagrams to visualise statistical models.

In this paper we first introduce a model-based extension of the Hasse diagram in which nodes represent fitted statistical model terms rather than categorical design factors. Secondly, we show how model terms such as continuous treatment terms, polynomial terms, and continuous unit factors such as covariates can be incorporated into the diagram while preserving the nesting and crossing relations implied by the design. Thirdly, we describe a practical workflow for moving from an experimental design table to a model-based Hasse diagram that makes explicit how modelling assumptions alter the number of model parameters required, the degrees of freedom, and the residual strata used for inference.
We emphasise that our contribution is primarily structural and interpretative rather than asymptotic or algorithmically optimal. The aim is not to introduce a new estimator or testing procedure, but to provide a graphical framework that links experimental design, model specification, and error structure in a way that is transparent to scientists and applied statisticians.

The paper is organised as follows: we briefly recapitulate the standard construction and interpretation of Hasse diagrams to visualise the design structure in Section~\ref{sec:hasse}. We then extend the use of Hasse diagrams to visualise the proposed statistical model in Section~\ref{sec:diagrammodel}. We first consider models involving only categorical factors in Section~\ref{sec:categoricalonly}. This is then developed in Section~\ref{sec:conttreat} to include continuous treatment factors to allow regression-type analyses. Finally in Section~\ref{sec:contunit} we build on this to include continuous unit factors, to allow for covariates in the model. We present an update to the algorithm of \citet{bate2016identifying,bate2016using} for deriving the new extended Hasse diagrams from experimental data in Section~\ref{sec:bate-algorithm}. In Section~\ref{sec:examples} we consider several more complex examples of experimental designs and their diagrams  and end with a discussion in Section~\ref{sec:discussion} and conclusions in Section~\ref{sec:conclusion}.

\section{Hasse diagrams}
\label{sec:hasse}
The 'Hasse diagram of the Experiment Structure' is a graphical tool to visualise the structure of the experimental design. Each experimental factor is represented by a node. The diagram is then drawn from top to bottom, where the unique top-node corresponds to the `grand mean', often denoted $U$ (for universe), $M$ (for mean), or `Mean'. A factor $B$ is written below factor $A$, and connected with an edge, if $B$ is nested in $A$, i.e., each level of $B$ corresponds to exactly one level of $A$, but each level of $A$ is associated with an arbitrary number of levels of $B$. Alternatively, two factors $A$ and $B$ are said to be crossed when each level of $A$ is combined with each level of $B$. This gives rise to a so-called generalised factor $A\wedge B$ that corresponds to the combinations of the levels of $A$ and $B$ and is nested within both $A$ and $B$. Crossed factors are not connected by edges. By construction, all factors are nested in the top-node. Hasse diagrams are transitive: if $C$ is nested in $B$, and $B$ nested in $A$, then $C$ is also nested in $A$. No edge is drawn between $A$ and $C$ in this case, as this nesting relationship is already implied via $B$. Finally, a Hasse diagram has a unique bottom node, often denoted $E$ (for error) or `Residual' that is nested in all other factors. It usually corresponds to the factor of the observational unit. In Hasse diagrams, we denote each factor by its name and denote random factors by underlining their label.

It is often helpful to distinguish treatment factors from unit factors. We can then create two separate Hasse diagrams; one for the Treatment Structure, visualising the relationships between treatment factors, and a corresponding diagram for the Unit Structure. The overall Experiment Structure is then found by identifying the `Mean' and `Residual' nodes of the two diagrams, and drawing an edge from each treatment factor to its experimental unit, i.e., the unit factor that the treatment is randomised to. Note that this might introduce new generalised factors between treatment and unit factors not present in the Treatment or Unit Structure. Adding these new nodes and cleaning up transitive edges yields the Hasse diagram for the Experiment Structure, also known as the `Hasse diagram of the Layout Structure' \citep{bate2016identifying} or the `Combined Hasse diagram' \citep{bailey2008design}.

\begin{figure}
\centering
\begin{subfigure}[b]{0.13\textwidth}\centering
\begin{tikzpicture}[hasse]
  \fac{M}{0,0}{Mean}{}{}
  \fac{A}{-0.6,1}{A}{}{}
  \fac{B}{0.6,1}{B}{}{}
  \fac{AB}{0,2}{A$\wedge$B}{}{}
  \fac{R}{0,3}{\underline{Residual}}{}{}
  \draw[edge] ([xshift=-1.8pt]M.south)--([xshift=1.7pt]A.north) ([xshift=1.8pt]M.south)--([xshift=-1.7pt]B.north) ([xshift=1.7pt]A.south)--([xshift=-1.8pt]AB.north) ([xshift=-1.7pt]B.south)--([xshift=1.8pt]AB.north) (AB.south)--(R.north);
\end{tikzpicture}
\caption{}\label{fig:ex-simplehasseA}
\end{subfigure}\hfill
\begin{subfigure}[b]{0.11\textwidth}\centering
\begin{tikzpicture}[hasse]
  \fac{M}{0,0}{Mean}{}{}
  \fac{Bl}{0,1}{\underline{Block}}{}{}
  \fac{R}{0,2}{\underline{Residual}}{}{}
  \draw[edge] (M.south)--(Bl.north) (Bl.south)--(R.north);
\end{tikzpicture}
\caption{}\label{fig:ex-simplehasseB}
\end{subfigure}\hfill
\begin{subfigure}[b]{0.41\textwidth}\centering
\begin{tikzpicture}[hasse]
  \fac{M}{0,0}{Mean}{1,1}{}
  \fac{Bl}{-2,1}{\underline{Block}}{4,1}{}
  \fac{A}{0,1}{A}{3,2}{}
  \fac{B}{2.4,1}{B}{2,1}{}
  \fac{BlA}{-2.4,2}{\underline{Block$\wedge$A}}{12,8}{}
  \fac{BlB}{0,2}{\underline{Block$\wedge$B}}{8,4}{}
  \fac{AB}{2.4,2}{A$\wedge$B}{6,2}{}
  \fac{BlAB}{0,3}{\underline{Block$\wedge$A$\wedge$B}}{24,5}{}
  \fac{R}{0,4}{\underline{Residual}}{24,0}{}
  \draw[edge] ([xshift=-6.0pt]M.south)--([xshift=6.0pt]Bl.north) (M.south)--(A.north) ([xshift=6.0pt]M.south)--([xshift=-1.7pt]B.north)
    (Bl.south)--(BlA.north) ([xshift=6.0pt]Bl.south)--([xshift=-6.0pt]BlB.north) ([xshift=-1.7pt]A.south)--([xshift=6.0pt]BlA.north) ([xshift=1.7pt]A.south)--([xshift=-5.0pt]AB.north) ([xshift=-1.7pt]B.south)--([xshift=6.0pt]BlB.north) (B.south)--(AB.north)
    ([xshift=6.0pt]BlA.south)--([xshift=-6.0pt]BlAB.north) (BlB.south)--(BlAB.north) ([xshift=-5.0pt]AB.south)--([xshift=6.0pt]BlAB.north) (BlAB.south)--(R.north);
    \path (-3.3,0) -- (3.3,0);
\end{tikzpicture}
\caption{}\label{fig:ex-simplehasseC}
\end{subfigure}\hfill
\begin{subfigure}[b]{0.32\textwidth}\centering
\begin{tikzpicture}[hasse]
  \fac{M}{0,0}{Mean}{1,1}{}
  \fac{Bl}{-1.6,1}{\underline{Block}}{4,1}{}
  \fac{A}{-0.12,1}{A}{3,2}{}
  \fac{B}{1.6,1}{B}{2,1}{}
  \fac{AB}{0.8,2}{A$\wedge$B}{6,2}{}
  \fac{R}{0,3}{\underline{Residual}}{24,17}{}
  \draw[edge] ([xshift=-5.7pt]M.south)--([xshift=5.7pt]Bl.north) ([xshift=-1.8pt]M.south)--([xshift=1.7pt]A.north) ([xshift=1.8pt]M.south)--([xshift=-1.7pt]B.north) ([xshift=1.7pt]A.south)--([xshift=-1.8pt]AB.north) ([xshift=-1.7pt]B.south)--([xshift=1.8pt]AB.north)
    (AB.south)--(R.north) ([xshift=5.7pt]Bl.south)--([xshift=-5.7pt]R.north);
    \path (-2.4,0) -- (2.4,0);
\end{tikzpicture}
\caption{}\label{fig:ex-simplehasseD}
\end{subfigure}
\caption{Hasse diagrams of the blocked factorial design: (a) Treatment Structure; (b) Unit Structure;
(c) Experiment Structure with all generalised factors; (d) Experiment Structure with
block-by-treatment generalised factors removed. Above each term in the diagram is a label of the form $[x,y]$, where $x$ is the number of levels of the factor/generalised factor present in the design and $y$ is the ANOVA-based degrees of freedom. Random effects are underlined.}
\label{fig:ex-simplehasse}
\end{figure}
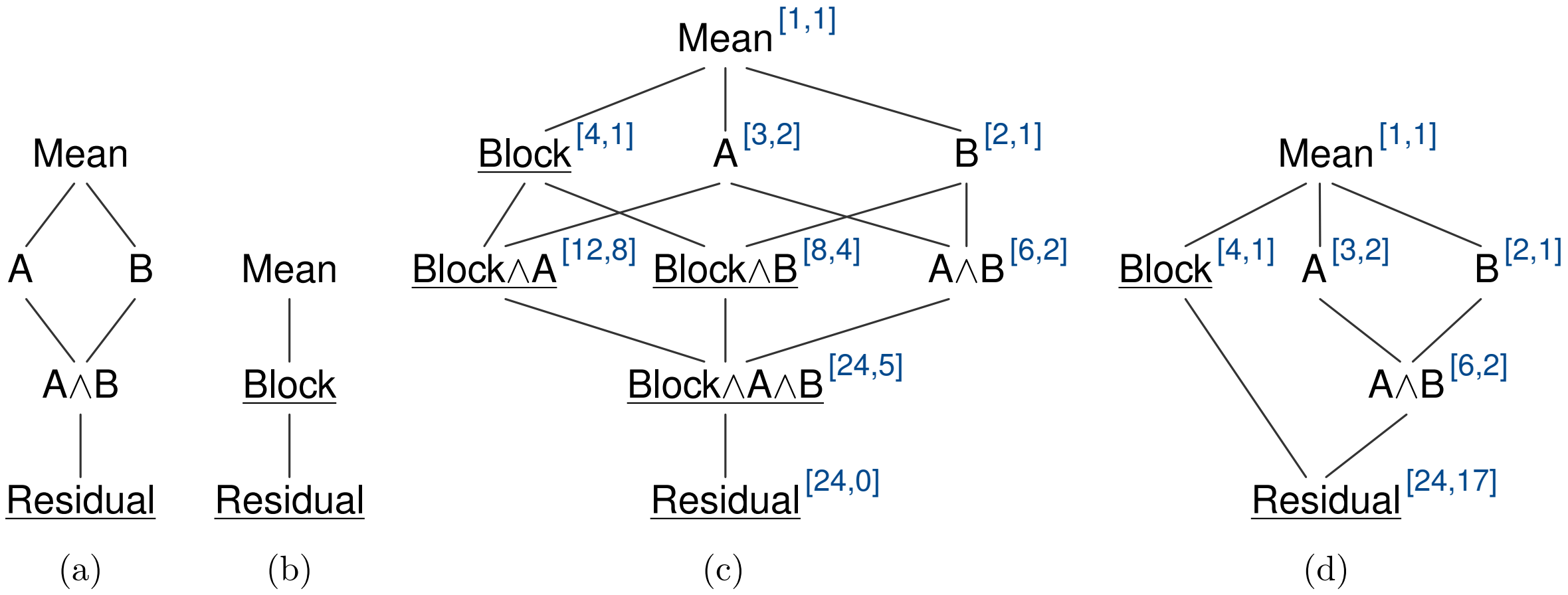

Consider a two treatment full-factorial block design, as shown in Figure \ref{fig:ex-simplehasse}. The Treatment Structure, with two crossed fixed treatment factors `A' and `B' and their generalised factor `A{$\wedge$}B', is shown in  Fig.~\ref{fig:ex-simplehasseA}, and the Unit Structure, consisting of a random blocking factor `Block' is shown in Fig.~\ref{fig:ex-simplehasseB}. Randomly assigning each treatment combination to one unit per block yields the Experiment Structure shown in Fig.~\ref{fig:ex-simplehasseC}, also known as the Layout Structure \citep{bate2016identifying}. To generate a list of terms for the mixed model that is `best justified' by the randomisation \citep{goos2012general} all block-by-treatment generalised factors are excluded. Hence we can simplify the Hasse diagram of this Experiment Structure to the Hasse diagram given in Fig.~\ref{fig:ex-simplehasseD}, also known as the 'Hasse diagram of the Restricted Layout Structure' \citep{bate2016using}. 

On the Hasse diagrams of the Experiment Structure the superscript $[n,d]$ above each factor indicates the number of levels present in the design, $n$, and the ANOVA-type degrees of freedom, $d$. The degrees of freedom of the mean node are 1 and for all other nodes are found by taking the number of levels of a factor and subtracting all degrees of freedom of factors it is nested in~\citep{tjur1984analysis}. For example, the Block$\wedge$A generalised factor in Fig.~\ref{fig:ex-simplehasseC} has 12 levels (three levels of `A' each combined with four levels of `Block'). It is nested in `Block' (1 degree of freedom), `A' (2 degrees of freedom), and `Mean' (1 degree of freedom) and hence its degrees of freedom are 12-1-2-1=8. Note that the degrees of freedom for the generalised factors in Fig.~\ref{fig:ex-simplehasseC} that are removed are moved to the residual degrees of freedom in Fig.~\ref{fig:ex-simplehasseD}.

\section{Hasse diagram of the Statistical Model }
\label{sec:diagrammodel}

We shall now visualise the statistical model by generating the `Hasse diagram of the Statistical Model'. For a proposed statistical model derived from a given experimental design, the Hasse diagram of the Statistical Model is a diagram whose nodes correspond to fitted model terms or random strata, and whose edges represent immediate nesting relations between those terms. A node may correspond either to (i) a categorical factor retained as such in the model, (ii) a continuous or polynomial `sub-model' used to represent the continuous effect of a factor, or (iii) a random term representing variation at a particular experimental stratum.

Each node has a label $(x,y)$, where $x$ is the number of parameters required to represent that term in the fitted model and $y$ is the associated ANOVA-type degrees of freedom after accounting for all terms above it in the diagram. For categorical factors, $x$ equals the number of levels. For continuous model terms, $x$ equals the number of coefficients in the chosen sub-model. The top node corresponds to the grand mean and the lowest random node represents the remaining variation after fitting all model terms retained above it.

This definition generalises the Hasse diagram of the Experiment Structure to allow a design factor to be represented by a lower-dimensional statistical sub-model. In these cases, the diagram records both the structural degrees of freedom present in the design and the model-based degrees of freedom in the analysis. Note to differentiate between labels describing the experiment structure and those describing the statistical model (in particular where both are required on the diagram) we use `[ ]' brackets for the former and `( )' brackets for the latter.

\subsection{Categorical treatment and unit factors}
\label{sec:categoricalonly}

If all factors are categorical, then the Hasse diagram of the Statistical Model will be the same as the Hasse diagram of the Experiment Structure, with the only changes being:

(i) Any generalised factors are replaced with model interaction terms (i.e. $A\wedge B$ is replaced with $A{:}B$). 

(ii) The structural labels for each of the factors/generalised factors (of the form $[x,y]$) are replaced with the numerically identical labels $(x,y)$. These new labels are placed below the term in the Hasse diagram of the Statistical Model.

In this case the Hasse diagram has a direct correspondence to a linear model suitable for analysing data from the experiment. For example, in the design visualised in Figure~\ref{fig:ex-simplehasseD}, an appropriate model would be 
\begin{equation}
\label{eq:ex-simplehasse}
y_{ijk} = \mu + \alpha_i + \beta_j + (\alpha\beta)_{ij} + b_k + e_{ijk}\;,
\end{equation}
where $\mu$ is the grand mean, $\alpha_i$ and $\beta_j$ provide the main effect parameters with $i=1,2,3$ and $j=1,2$, $(\alpha\beta)_{ij}$ are the interaction parameters, $b_k$ is the random offset for block $k$ with $k=1\dots 4$, and $e_{ijk}$ are the (random) residuals. Under standard assumptions, $b_k\sim N(0,\sigma_b^2)$ and $e_{ijk}\sim N(0,\sigma_e^2)$ are all independent. Note that there are three parameters $\alpha_i$, one per level of factor `A', but only two estimable functions of these parameters, given the grand mean. This is reflected in the degrees of freedom for factor `A'. Hence, the number of levels of a factor corresponds to the number of parameters it generates in the linear model, and its degrees of freedom correspond to the `free' parameters left after fitting all the model terms in which the factor is nested. Removing all the interactions involving Block thus reduces the number of parameters in the model and hence increases the Residual degrees of freedom.

\subsection{Continuous treatment factors}
\label{sec:conttreat}

\begin{figure}
\centering
\begin{subfigure}[b]{0.32\textwidth}\centering
\begin{tikzpicture}[hasse]
  \fac{M}{0,0}{Mean}{}{1,1}
  \fac{Ms}{-1.2,1}{\underline{Mouse}}{}{8,7}
  \fac{Ds}{1.2,1}{Dose}{}{4,3}
  \fac{R}{0,2}{\underline{Residual}}{}{32,21}
  \draw[edge] ([xshift=-3pt]M.south)--([xshift=3pt]Ms.north) ([xshift=3pt]M.south)--([xshift=-3pt]Ds.north)
              ([xshift=3pt]Ms.south)--([xshift=-3pt]R.north) ([xshift=-3pt]Ds.south)--([xshift=3pt]R.north);
  \path (-2.35,0) -- (2.35,0);
\end{tikzpicture}
\caption{}\label{fig:ex-lmmA}
\end{subfigure}\hfill
\begin{subfigure}[b]{0.32\textwidth}\centering
\begin{tikzpicture}[hasse]
  \fac{M}{0.1,0}{Mean}{}{1,1}
  \fac{Ms}{-1.2,1}{\underline{Mouse}}{}{8,7}
  \fac{Ds}{1.3,1}{Dose$_\text{lin}$}{}{2,1}
  \fac{R}{0.05,2}{\underline{Residual}}{}{32,23}
  \draw[edge] ([xshift=-3pt]M.south)--([xshift=3pt]Ms.north) ([xshift=3pt]M.south)--([xshift=-3pt]Ds.north)
              ([xshift=3pt]Ms.south)--([xshift=-3pt]R.north) ([xshift=-3pt]Ds.south)--([xshift=3pt]R.north);
  \path (-2.4,0) -- (2.5,0);
\end{tikzpicture}
\caption{}\label{fig:ex-lmmB}
\end{subfigure}\hfill
\begin{subfigure}[b]{0.32\textwidth}\centering
\begin{tikzpicture}[hasse]
  \fac{M}{0.2,0}{Mean}{}{1,1}
  \fac{Ms}{-1.2,1}{\underline{Mouse}}{}{8,7}
  \fac{Ds}{1.6,1}{Dose$_\text{linquad}$}{}{3,2}
  \fac{R}{0.2,2}{\underline{Residual}}{}{32,22}
  \draw[edge] ([xshift=-3pt]M.south)--([xshift=3pt]Ms.north) ([xshift=3pt]M.south)--([xshift=-5pt]Ds.north)
              ([xshift=3pt]Ms.south)--([xshift=-3pt]R.north) ([xshift=-5pt]Ds.south)--([xshift=3pt]R.north);
    \path (-2.4,0) -- (3.0,0);
\end{tikzpicture}
\caption{}\label{fig:ex-lmmC}
\end{subfigure}

\vspace{4ex}

\begin{subfigure}[b]{0.38\textwidth}\centering
\begin{tikzpicture}[hasse, y=-1.3cm]
  \fac{M}{0.2,0}{Mean}{}{1,1}
  \fac{Ms}{-1.2,1}{\underline{Mouse}}{}{8,7}
  \fac{Dl}{1.6,1}{Dose$_\text{lin}$}{}{2,1}
  \fac{Dq}{1.6,2}{Dose$_\text{lin}$:Dose$_\text{linquad}$}{}{3,1}
  \fac{R}{0.2,3}{\underline{Residual}}{}{32,22}
  \draw[edge] ([xshift=-3pt]M.south)--([xshift=3pt]Ms.north) ([xshift=3pt]M.south)--([xshift=-5pt]Dl.north)
              ([xshift=3pt]Ms.south)--([xshift=-3pt]R.north)
              (Dl.south)--(Dq.north)
              ([xshift=-5pt]Dq.south)--([xshift=3pt]R.north);
   \path (-2.6,0) -- (3.1,0);
\end{tikzpicture}
\caption{}\label{fig:ex-lmmD}
\end{subfigure}\hspace{0.06\textwidth}%
\begin{subfigure}[b]{0.34\textwidth}\centering
\begin{tikzpicture}[hasse, y=-1.3cm]
  \fac{M}{0,0}{Mean}{}{1,1}
  \fac{Ms}{-1.4,1}{\underline{Mouse}}{}{8,7}
  \fac{Dl}{2.2,1}{Dose$_\text{lin}$}{}{2,1}
  \fac{MsDl}{-1.4,2}{\underline{Mouse:Dose$_\text{lin}$}}{}{16,7}
  \fac{Dq}{2.2,2}{Dose$_\text{lin}$:Dose$_\text{linquad}$}{}{3,1}
  \fac{R}{0.2,3}{\underline{Residual}}{}{32,15}
  \draw[edge] ([xshift=-3pt]M.south)--([xshift=4pt]Ms.north) ([xshift=3pt]M.south)--([xshift=-4pt]Dl.north)
              (Ms.south)--(MsDl.north) ([xshift=-4pt]Dl.south)--([xshift=8pt]MsDl.north) (Dl.south)--(Dq.north)
              ([xshift=8pt]MsDl.south)--([xshift=-3pt]R.north) ([xshift=-4pt]Dq.south)--([xshift=3pt]R.north);
  \path (-2.5,0) -- (3.2,0);
\end{tikzpicture}
\caption{}\label{fig:ex-lmmE}
\end{subfigure}
\caption{Hasse diagrams of the Statistical Model of the dose-response experiment: (a) with categorical dose factor; (b) assuming linear dose-response; (c) assuming quadratic dose-response; (d) extracting a linear submodel from linear-quadratic model; (e) assuming linear-quadratic dose-response with slope-by-mouse interaction. Underneath each term in the diagram is a label of the form $(x,y)$, where $x$ is the number of parameters required to estimate the model term and $y$ is the ANOVA-based degrees of freedom. Random effects are underlined. Note container boxes, defined in Section 4 below, are excluded for clarity.}
\label{fig:ex-lmm}
\end{figure}
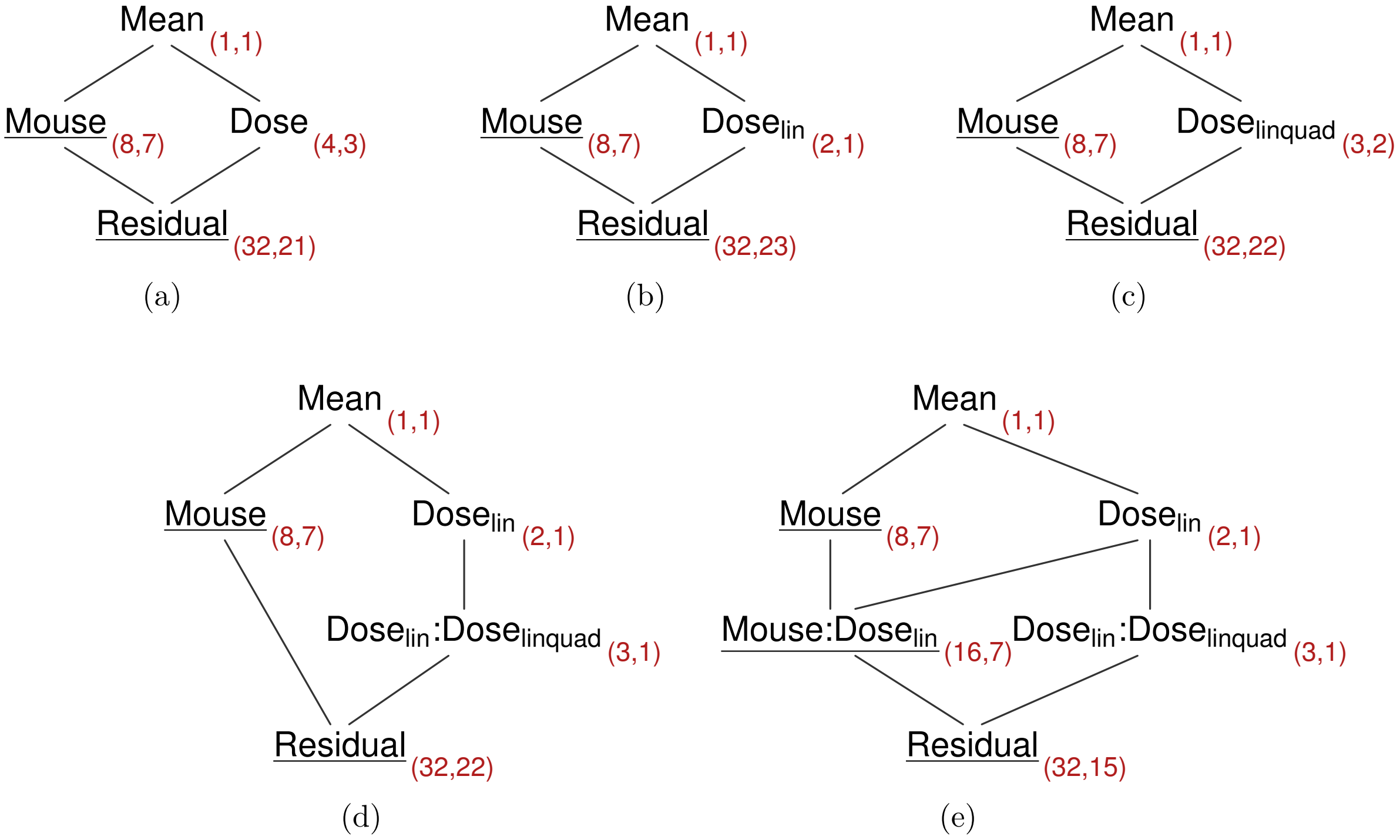

As commented above, not all statistical models involve only categorical factors. In this section we shall extend the Hasse diagram of the Statistical Model to include continuous treatment factors. For example, consider a dose-response experiment where four doses of a substance are administered sequentially to each of eight mice in a `within-subject' design \citep{michaelides2026framework}. This provides data to estimate a dose-response relationship, but we should also account for the biological inter-mice variation. Using standard analysis of variance, we might use a four-level categorical treatment factor `Dose' crossed with an eight-level unit categorical factor `Mouse' with negligible interaction as shown in Fig.~\ref{fig:ex-lmmA}. The factor `Mouse' serves as a blocking factor, grouping all measurements of the same mouse and allowing for a random offset per mouse. The model is
\begin{equation}
    \label{eq:lmmA}
    y_{ij} = \mu + \alpha_i + b_j + e_{ij}\;,
\end{equation}
with intercept $\mu$, four treatment parameters $\alpha_i$ with $i=1,\dots, 4$, random offsets $b_j$ with $j=1,\dots, 8$, and 32 residuals $e_{ij}$. This model imposes no structure on the Dose factor, even though we may suspect at least a monotonically increasing response with increasing dose.

If we have reason to believe that the dose-response relation is actually linear, a linear mixed model with common slope and random offset (per mouse) would be more appropriate. The factor `Dose' is still a treatment factor with four levels (in the design), but our linearity assumption implies we only need two parameters in our model (intercept and slope) to estimate this effect, where the intercept is confounded with the `Mean' factor, leaving one degree of freedom required for the slope. This modeling decision is shown in Fig.~\ref{fig:ex-lmmB}. The corresponding model is
\begin{equation}
    \label{eq:lmmB}
    y_{ij} = \underbrace{\mu}_{\mathclap{\text{`Mean'}}} 
             \;+\;  \underbrace{(\beta_0 + \beta_1\cdot d_i)}_{\text{`Dose$_{lin}$'}}
    \;+\; \underbrace{b_j}_{\mathclap{\text{`Mouse'}}}
    \;+\; \underbrace{e_{ij}}_{\mathclap{\text{`Residual'}}}
    \;,
\end{equation}
where $\mu$, $b_j$, $e_{ij}$ are as before, $d_i$ is the (numerical) dose, and $\beta_0, \beta_1$ provide the dose-response model. Clearly, $\beta_0$ is confounded with $\mu$, leaving a single degree of freedom for the dose-response model. In contrast to the ANOVA model, the assumption of a linear relationship between dose and response requires only one rather than three degrees of freedom. Following the standard procedure for calculating degrees of freedom---subtracting the DF of all `above' factors from the number of levels/parameters---we find that the remaining two degrees of freedom are now assigned to `Residual' which is the closest random factor nested in `Dose' and hence its experimental unit. This increases power of tests and precision of estimates at the cost of a stronger assumption of linearity rather than an arbitrary relationship.

With four dose levels per mouse in the original design, a more complex dose-response relation could be estimated, for example, a polynomial relation. An example is shown in Fig.~\ref{fig:ex-lmmC}, where a quadratic relation is assumed. Note that the linear-quadratic term has three parameters, corresponding to its intercept, slope, and curvature parameter. The corresponding model is
\begin{equation}
    \label{eq:lmmC}
    y_{ij} = \underbrace{\mu}_{\mathclap{\text{`Mean'}}} 
    \;+\; \underbrace{(\beta_0 + \beta_1\cdot d_i+ \beta_2\cdot d_i^2)}_{\text{`Dose$_{linquad}$'}} 
    \;+\; \underbrace{b_j}_{\mathclap{\text{`Mouse'}}}
    \;+\; \underbrace{e_{ij}}_{\mathclap{\text{`Residual'}}}\;.
\end{equation}
with confounding of parameters $\{\mu,\beta_0\}$. 

We could equivalently separate the `Dose$_{linquad}$' factor into two nested factors: `Dose$_{lin}$:Dose$_{linquad}$' nested in `Dose$_{lin}$', where the linear factor corresponds to the submodel $\beta_0+\beta_1\cdot d$ with two levels and one degree of freedom, and the linear-quadratic factor corresponds to the previous linear-quadratic submodel $\gamma_0+\gamma_1\cdot d+\gamma_2\cdot d^2$ after adjusting for the linear term. This submodel still has three levels but now only one degree of freedom (Fig.~\ref{fig:ex-lmmD}): 
\begin{equation}
    \label{eq:lmmD}
    y_{ij} = \underbrace{\mu}_{\mathclap{\text{`Mean'}}}
    \;+\; \underbrace{(\beta_0 + \beta_1\cdot d_i)}_{\text{`Dose$_{lin}$'}}
    \;+\; \underbrace{(\gamma_0 + \gamma_1\cdot d_i + \gamma_2\cdot d_i^2)}_{\text{`Dose$_{lin}$:Dose$_{linquad}$'}}
    \;+\; \underbrace{b_j}_{\mathclap{\text{`Mouse'}}}
    \;+\; \underbrace{e_{ij}}_{\mathclap{\text{`Residual'}}}\;.
\end{equation}
This model confounds parameters $\{\mu,\beta_0,\gamma_0\}$ and $\{\beta_1,\gamma_1\}$. The nesting relationship results from the fact that the `Dose$_{linquad}$' model contains the `Dose$_{lin}$' model (in the same way that `Dose$_{lin}$' contains the constant `Mean' model). Indeed, note that the factor `Dose$_{lin}$:Dose$_{linquad}$' now describes data with intercept zero and slope zero due to the preceding adjustment by `Dose$_{lin}$'. Hence, the coefficients $\gamma_0$ and $\gamma_1$ are zero by construction.

The decision between these alternatives is largely a practical one: explicitly separating out the linear factor allows modeling of interactions of the linear but not the quadratic part with a categorical factor to introduce a shared curvature but mouse-dependent slope parameters, for example. This is shown in Figure~\ref{fig:ex-lmmE}, which also contains the interaction term between `Mouse' and `Dose$_{lin}$' to allow mouse-specific slope parameters. For this example, the model reads
\begin{equation}
    \label{eq:lmmD}
    y_{ij} = \underbrace{\mu}_{\mathclap{\text{`Mean'}}}
    \;+\; \underbrace{(\beta_0 + \beta_1\cdot d_i)}_{\text{`Dose$_{lin}$'}}
    \;+\; \underbrace{(\beta_{0,j} + \beta_{1,j}\cdot d_i)}_{\text{`Mouse:Dose$_{lin}$'}}
    \;+\; \underbrace{(\gamma_0 + \gamma_1\cdot d_i + \gamma_2\cdot d_i^2)}_{\text{`Dose$_{lin}$:Dose$_{linquad}$'}}
    \;+\; \underbrace{b_j}_{\mathclap{\text{`Mouse'}}}
    \;+\; \underbrace{e_{ij}}_{\mathclap{\text{`Residual'}}}\;,
\end{equation}
and we can reduce this model by merging parameters to
\begin{align}
    y_{ij} &= \underbrace{(\mu + \beta_0 + \gamma_0)}_{\mu'}
            + \underbrace{(\beta_1 + \gamma_1)}_{\beta_1'}\cdot d_i
            + \underbrace{(\beta_{0,j} + b_j)}_{b_j'}
            + \beta_{1,j}\cdot d_i + \gamma_2\cdot d_i^2 + e_{ij} \nonumber\\
           &= (\mu' + b_j') + (\beta_1' + \beta_{1,j})\cdot d_i
            + \gamma_2\cdot d_i^2 + e_{ij}\;. \label{eq:lmmD-reduced}
\end{align}
This is a standard random-intercept, random-slope model with shared curvature term. The parameters $\beta_0$ and $\beta_1$ can be interpreted as the average intercept and slope, while $\beta_{0,j}$ and $\beta_{1,j}$ are the mouse-specific deviations, representing the interactions. With eight interactions, we require seven additional degrees of freedom from the residuals for accommodating this model. Again, there is a direct correspondence between the factors in the diagram, their levels and degrees of freedom (Fig.~\ref{fig:ex-lmmE}), and the model parameters. Note that a purely quadratic model (Dose$_\text{quad}$) with two parameters and one DF, corresponding to a mean and quadratic term $\gamma_0+\gamma_2\cdot d^2$ without the linear term, would violate the marginality principle~\citep{nelder1977reformulation}.

\subsection{Continuous unit factors}
\label{sec:contunit}
The continuous factor `Dose' in the previous example is under full control of the experimenter and hence is a treatment factor. Meanwhile, concomitant measurements such as covariates also play an important role in many analyses to improve precision of estimates. They serve as a continuous analog to blocking factors. Because they are not under control of the experimenter, they are unit factors and causal inference involving them can be more difficult. Their interpretation is therefore different from continuous treatment factors in the same way that the interpretation of categorical treatment factors and blocking factors differs.

\begin{figure}
  \centering
  \begin{subfigure}{0.3\textwidth}\centering
     \begin{tikzpicture}[hasse]
      \fac{M}{0,0}{Mean}{}{}
      \fac{D}{0,1}{Drug}{}{}
      \fac{R}{0,2}{\underline{Residual}}{}{}
      \draw[edge] (M.south)--(D.north) (D.south)--(R.north);
    \end{tikzpicture}
    \caption{}
    \label{fig:ex-covariateA}
  \end{subfigure}
  \hfill
  \begin{subfigure}{0.3\textwidth}\centering
    \begin{tikzpicture}[hasse]
      \fac{M}{0,0}{Mean}{}{}
      \fac{BW}{0,1}{BW}{}{}
      \fac{R}{0,2}{\underline{Residual}}{}{}
      \draw[edge] (M.south)--(BW.north) (BW.south)--(R.north);
    \end{tikzpicture}
    \caption{}
    \label{fig:ex-covariateB}
  \end{subfigure}
  \hfill
  \begin{subfigure}{0.3\textwidth}\centering
    \begin{tikzpicture}[hasse]
      \fac{M}{0,0}{Mean}{}{1,1}
      \fac{BW}{-1.2,1.2}{BW}{}{2,1}
      \fac{D}{1.2,1.2}{Drug}{}{3,2}
      \fac{R}{0,2.5}{\underline{Residual}}{}{12,8}
      \draw[edge] ([xshift=-1.8pt]M.south)--([xshift=1.7pt]BW.north) ([xshift=1.8pt]M.south)--([xshift=-1.7pt]D.north) ([xshift=1.7pt]BW.south)--([xshift=-1.8pt]R.north) ([xshift=-1.7pt]D.south)--([xshift=1.8pt]R.north) ;
      \path (-2.3,0) -- (2.3,0);
    \end{tikzpicture}
    \caption{}
    \label{fig:ex-covariateC}
  \end{subfigure}
  \caption{Hasse diagrams for animal experiment testing three drugs and adjusting for body weight: (a) Treatment Structure; (b) Unit Structure; (c) Statistical Model.
     Underneath each term in the diagram is a label of the form $(a,b)$, where $a$ is the number of parameters required to estimate the model term and $b$ is the ANOVA-based degrees of freedom. Random effects are underlined.}
  \label{fig:ex-covariate}
\end{figure}
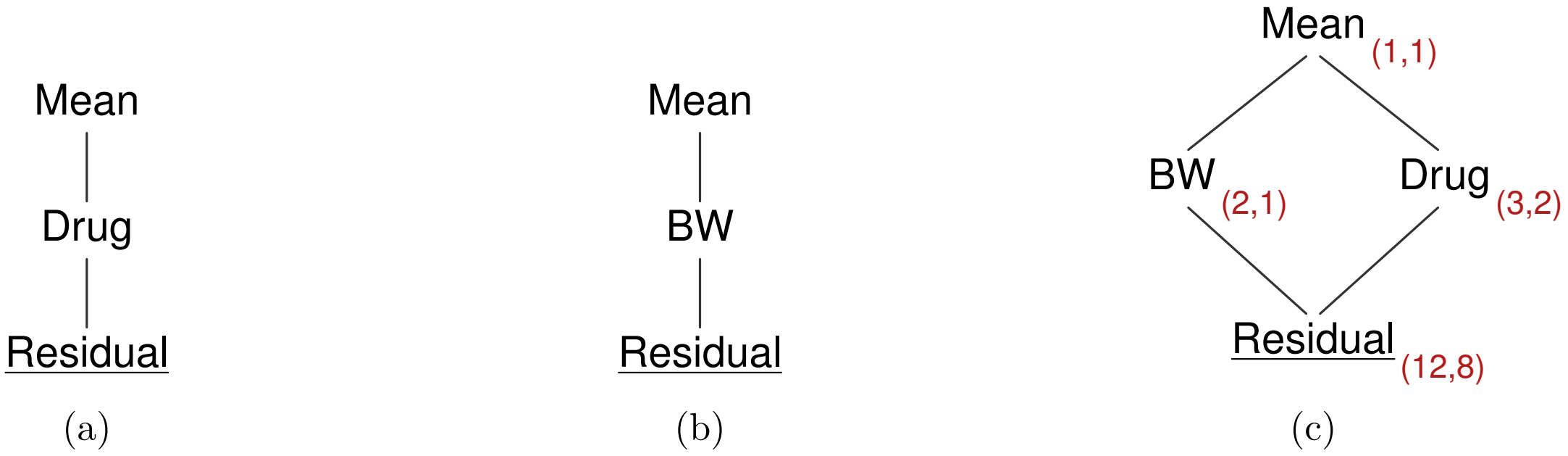

Importantly, a continuous unit factor is always associated with a categorical unit factor. The latter represents the `physical' unit while the former represents the measurement taken on that unit. For example, body weight is a common parameter measured in animal studies, and often correlates with the responses, e.g., drug concentrations in plasma serum. Here, each body weight measurement (a level of the continuous factor) is associated with one animal (a level of the nested categorical unit factor). The animal factor then corresponds to the (potentially averaged) response values associated with each animal adjusted for body weight. Consequently, body weight and animal are completely confounded without further assumptions on the covariate model. Note that the lowest-level residual factor is also associated implicitly with the continuous-level measurement taken here, but these two categorical and continuous factors are always fully confounded and hence not distinguished.

A simple example is shown in Figure~\ref{fig:ex-covariate}, where three drugs are tested on four mice each, and body weight is used as a covariate. The Hasse diagram of the Treatment Structure is given in Figure~\ref{fig:ex-covariateA} and the Hasse diagram of the Unit Structure is given in Figure~\ref{fig:ex-covariateB}. The Hasse diagram of the Statistical Model is given in Figure~\ref{fig:ex-covariateC}, where we assume a simple linear relationship between the response variable and the body weight measurement, and hence the model term `BW' requires two parameters to estimate it (mean and slope) and one degree of freedom. We also assume no interaction between the body weight effect and the drug and therefore ignore the interaction term between them. The associated model is
\begin{equation*}
    y_{ij} = \mu + \alpha_i + (\beta_0+\beta_1\cdot bw_{ij}) + e_{ij}\;,
\end{equation*}
where $\mu$ is the grand mean, $\alpha_i$ are the drug parameters with $i=1,2,3$, $\beta_0$ is confounded with $\mu$, $\beta_1$ is the covariate adjustment, $bw_{ij}$ is the body weight of mouse $j$ in treatment group $i$ with $j=1,\dots, 4$, and $e_{ij}$ is the residual of that mouse.

In practice, modelling a continuous unit factor also requires additional decisions not represented fully by the diagram alone. These include whether the covariate effect is common across treatment groups or interacts with treatment, whether centring or scaling is desirable for interpretation, and whether the covariate is measured with sufficient precision to justify treating it as fixed and error-free. The framework proposed here records the chosen structural role of the covariate in the model, but it does not remove the need for statistical judgement regarding interpretation and adequacy of the covariate model.

\subsection{Summary of Hasse diagram properties}

Examples of Hasse diagrams of the Experiment Structure and the Model Structure are presented below. Although these diagrams share many features, including the nesting and crossing of factors/model terms, they also differ in several respects. A description of these similarities and differences, and a summary of the features displayed in the diagrams presented in this paper, is provided in Table~\ref{tab:notation}.

\begin{table}[H]
\centering
\caption{A summary of the notation used in the Hasse diagrams of thr Experiment Structure, the Restricted Layout Structure and the Statistical Model.}
\label{tab:notation}
\small
\renewcommand{\arraystretch}{1.25}
\begin{tabular}{@{}p{0.17\linewidth} p{0.17\linewidth} p{0.58\linewidth}@{}}
\hline
\textbf{Hasse diagram} & \raggedright\textbf{Diagram property} & \textbf{Description}\\
\hline
\raggedright Experiment Structure
  & $[x,y]$
  & Node label where $x$ is the number of levels of the factor in the design and $y$ is the ANOVA-based degrees of freedom.\\
  & $[x(z),y]$
  & Node label where $x$ and $y$ are as above and $z$ is the maximum possible number of levels (obtained by multiplying together the numbers of levels of the factors defining the generalised factor).\\
\hline
\raggedright Restricted Layout Structure
  & $\rightarrow$
  & Randomisation arrow represents the randomisation performed, where A$\rightarrow$B implies the levels of factor A are randomised to the levels of factor B \citep{bate2016using}.\\
\hline
\raggedright Statistical Model
  & $(a,b)$
  & Node label where $a$ is the number of parameters required to estimate the model term and $b$ is the ANOVA-based degrees of freedom.\\
  & \raggedright Dashed boxes
  & Indicates partition of categorical factor/generalised factor DF into linear model DF and lack of fit DF.\\
  & Grey boxes
  & Indicates decomposition of residuals into lack of fit and pure error.\\
\hline
All diagrams
  & \raggedright Nodes underlined
  & Random factors, generalised factors or model effects.\\
  & $=$
  & A node contains two factor names, separated by an `$=$' sign, if the two factors are equivalent in the design \citep{bate2016identifying}.\\
\hline
\end{tabular}
\end{table}

\newpage
\section{Procedure for generating models for analysing experimental data}
\label{sec:bate-algorithm}

This section formalizes the proposed workflow for the automatic derivation of a Model Structure by expressing it as an 8 stage algorithm. The input is the experimental design table augmented by user-supplied modelling choices for any factors to be treated as continuous, polynomial, or covariate terms. The workflow extends the approach described in \citet{bate2016identifying} (Stages 1 to 6) and \citet{bate2016using} (Stage 7). The Stage 8 output is a Hasse diagram of the Model Structure whose nodes are labelled by a count of the number of associated parameters and the model-based degrees of freedom. 

Some steps are data-driven, whereas others require scientific judgement. In particular, the classification of factors as treatment or unit factors, the choice of functional form for continuous terms, and the inclusion or omission of interactions cannot in general be determined automatically from the data alone. The algorithm therefore does not distinguish between Treatment Structure and Unit Structure.

\subsection{Stage 1 -- Identifying the factors}
  A list of the factors corresponding to all the sources of variability in the experiment, either `nuisance' or `of interest'.
\subsection{Stage 2 -- Identifying the factor levels}
  In the second stage, researchers must uniquely define the levels of each factor. This step is essential to algorithmically identify the structure of the design.

\subsection{Stage 3 -- Experiment Scheme}
In the early stages of planning an experiment, \citet{bate2016identifying} define the Experiment Scheme as the set of decisions that are taken when setting up a design. This includes: 

\begin{enumerate}

\item A list of the factors and factor  levels, as described in stages 1 and 2.

\item
  A list of the properties the design should ideally possess, for example the decision to equally replicate treatments.
\item
  The type of design (for example block, split-plot or crossover).
\item
  Where possible the non-randomised experimental design itself.
\item
  Whether the factors are to be modelled as categorical or continuous. For continuous factors this will influence the number of levels required within the design. So at least three levels are required if a quadratic polynomial is expected to be required to model the effect of the factor.
\item
  The nature of the responses to be measured, for example are they binary, continuous, normally distributed etc., and whether any covariates can be recorded.
\end{enumerate}

\subsection{Stage 4 -- The Layout Structure}
This stage involves identifying the structure of the experimental design where all factors are assumed to be categorical. \citet{bate2016identifying} describe an algorithm which can be used to generate a list of `structural objects', called the Layout Structure, based on the factors in the design and the relationships between them. 

\subsection{Stage 5 -- The degrees of freedom}
In stage five, the degrees of freedom (DF) can be calculated by the subtraction method \citep{tjur1984analysis}. This can be easily performed in conjunction with the Hasse diagram. This will identify any potential weaknesses in the design, for example caused by a lack of replication.

\subsection{Stage 6 -- The Hasse diagram of the Experiment Structure}
The Layout Structure can then be visualised using a Hasse diagram, as implemented in the R package `hassediagrams' \citep{michaelides2026hassediagrams,hassediagrams_pkg}. Included on the Hasse diagrams (in square brackets) are the `structural degrees of freedom' that are generated assuming all factors are categorical. 
Factors corresponding to random effects are underlined to differentiate them from fixed effects.

\subsection{Stage 7 -- Accounting for the randomisation}
Once the structure of the design has been identified, the next step is to consider the randomisation of the experiment. This effectively reduces the Layout Structure to remove any inter-tier interactions \citep{brien2009decomposition}, such as Treatment-Block interactions, that are not, in some sense, justified by the randomisation \citep{goos2012general}. \citet{bate2016using} define this reduced list as the `Restricted Layout Structure' that is made up of `randomisation objects'. The Restricted Layout Structure can be visualised using a Hasse diagram, where the randomisations performed are represented by randomisation arrows.

\subsection{Stage 8 -- The Hasse diagram of the Model Structure}

Stages 1 to 7 identify the structure of the experimental design and account for the randomisation, following \citet{bate2016identifying,bate2016using}. The extension proposed here occurs at the model-specification stage. For each factor/generalised factor that is not retained as a categorical model term, the scientist specifies a lower-dimensional sub-model. The approach involves:
\begin{enumerate}
\item
Replacing the original factor/generalised factor node by one or more model-term nodes corresponding to the chosen sub-model.
\item Assigning each model term with a label containing the parameter count and ANOVA-based degrees of freedom.
\item Transfer unused structural degrees of freedom to the nearest lower random term.
\item Update the residual labels accordingly.
\end{enumerate}
This approach preserves the nesting relations required by marginality.

\subsubsection{Stage 8a -- Visualising the statistical model with categorical terms only}
Any entry in the Restricted Layout Structure is included in the statistical model. If the randomisation object involves a single factor, then a main effect corresponding to that factor is included. If the randomisation object involves multiple factors, then it is replaced by the corresponding interaction term in the model. A label is included underneath every term in the model where the first entry corresponds to the number of parameters required to estimate the term and the second to the degrees of freedom (calculated using the subtraction method described above). As commented above the final model can be represented by a Hasse diagram that is identical to the Hasse diagram of the Experiment Structure, other than using the interaction `:' notation and the term labels included below the term and of the form `( )'. 

\subsubsection{Stage 8b -- Visualising the statistical model including continuous terms}
The approach described in Stage 8a can be extended to account for continuous terms in the statistical model. On the Hasse diagram of the Experiment Structure, each of the categorical terms generated in Stage 7 that are treated as continuous are surrounded by a container box. The total number of categorical levels of the factor and the structural degrees of freedom are placed in square brackets above the box. The categorical term within the container box is then broken down based on how the term is to be modelled. Where a nested term is required to satisfy marginality (for example, the linear component when fitting a quadratic model) then include both terms within the container box on the Hasse diagram to highlight both terms originate from the same structural object. The nesting of the models can be represented by vertical lines on the Hasse diagram following the same principal as for the Hasse diagram of the Experiment Structure.

The number of parameters required to fit the model term and model-based degrees of freedom are included below the new terms of the form `(x,y)' as before. Suppose a structural factor in the experiment has $d_{structural}$ degrees of freedom when treated categorically, but is represented in the statistical model by a lower-dimensional sub-model with $d_{model} < d_{structural}$ degrees of freedom. Then the remaining $d_{structural}-d_{model}$ degrees of freedom are not lost; rather, they are reassigned to the nearest lower random stratum nested within that factor, provided that this stratum is the experimental unit against which the factor is to be assessed. This redistribution should be understood as a model-structuring device for orthogonal or near-orthogonal multistratum settings. It records that the reduced-dimensional representation of the factor leaves additional variation available in the random term below. In non-orthogonal settings, or in the presence of imbalance, missing data, or more general mixed-model covariance structures, the diagram should be interpreted as describing the intended model structure and nominal degrees of freedom, rather than replacing the software-specific inferential calculations.

\section{Further examples}
\label{sec:examples}
In this section, we present several additional examples to demonstrate the handling of complex designs with categorical and continuous factors. In each case, the Hasse diagram of the Statistical Model should be read not only as a visual summary of the design but also as a guide for constructing the corresponding linear or mixed model: fixed effects correspond to non-underlined terms, while underlined terms indicate random strata or residual components. In this sense, the Hasse diagram of the Statistical Model serves as an intermediate representation between the experimental design table and a software-specific model formula.

\subsection{Example 1 -- Effect of temperature on eye facets}

\citet[Example 42]{fisher1925} describe an experiment to assess the influence of temperature on the number of eye facets in \textit{Drosophilia melanogaster}, in particular, if the relationship is linear.

In the experiment 9 arrays, at 9 different temperatures were assessed and each array was measured multiple times, see Table 50 \citep{fisher1925}. A total of 823 measurements were taken across the 9 arrays. The study therefore consists of a Temperature factor (at 9 levels), which is completely confounded with the Array factor (also 9 levels), and a Readings factor (at 823 levels).

\begin{figure}
  \centering
  \begin{subfigure}{0.3\textwidth}\centering
    \begin{tikzpicture}[hasse]
      \fac{M}{0,0}{Mean}{1,1}{}
      \fac{D}{0,1}{Temperature=Array}{9,8}{}
      \fac{R}{0,2}{\underline{Reading}}{823,814}{}
      \draw[edge] (M.south)--(D.north) (D.south)--(R.north);
      \path (-2.2,0) -- (2.2,2.37);
    \end{tikzpicture}
    \caption{}
    \label{fig:ex-temperaturea}
  \end{subfigure}
  \hfill
  \begin{subfigure}{0.3\textwidth}\centering
    \begin{tikzpicture}[hasse]
      \fac{M}{0,0}{Mean}{1,1}{}
      \fac{D}{0,1}{Temperature$\to$Array}{9,8}{}
      \fac{R}{0,2}{\underline{Reading}}{823,814}{}
      \draw[edge] (M.south)--(D.north) (D.south)--(R.north);
      \path (-2.25,0) -- (2.25,2.37);
    \end{tikzpicture}
    \caption{}
    \label{fig:ex-temperatureb}
  \end{subfigure}
  \hfill
  \begin{subfigure}{0.3\textwidth}\centering
    \begin{tikzpicture}[hasse]
      \fac{M}{0,0}{Mean}{}{1,1}
      \fac{D}{0,1}{Temperature=Array}{}{9,8}
      \fac{R}{0,2}{\underline{Reading}}{}{823,814}
      \draw[edge] (M.south)--(D.north) (D.south)--(R.north);
      \path (-2.2,0) -- (2.2,0);
    \end{tikzpicture}
    \caption{}
    \label{fig:ex-temperaturec}
  \end{subfigure}
  \caption{Hasse diagrams of temperature on eye facets example: (a) Experiment Structure; (b) Restricted Layout Structure; (c) Statistical Model (all factors categorical). Above each term in the diagram is a label of the form $[x,y]$, where $x$ is the number of levels of the factor in the design and $y$ is the ANOVA-based degrees of freedom. Underneath each term in the diagram is a label of the form $(a,b)$, where $a$ is the number of parameters required to estimate the model term and $b$ is the ANOVA-based degrees of freedom. Random effects are underlined.}
  \label{fig:ex-temperature}
\end{figure}
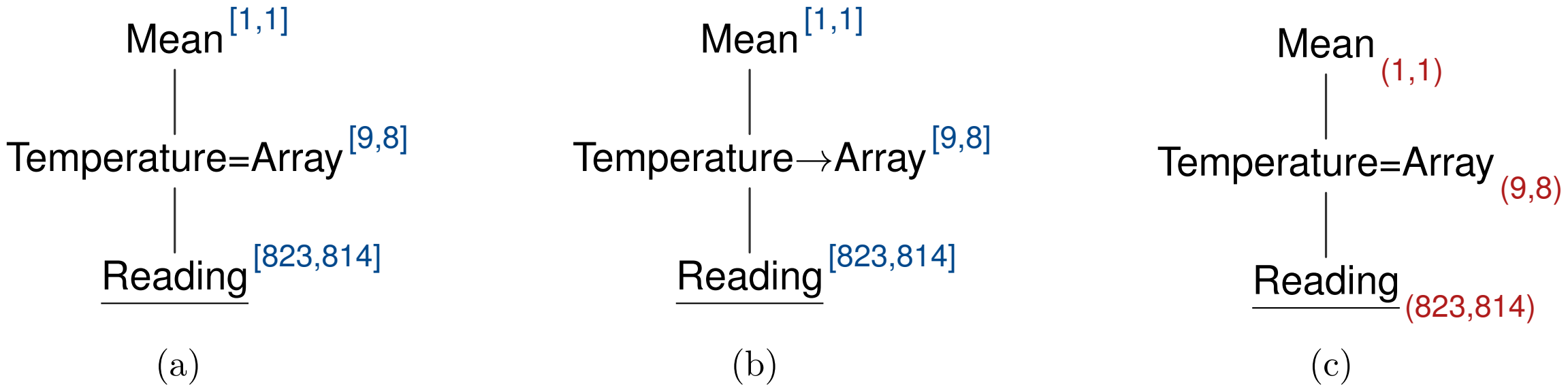

The Hasse diagrams constructed by the algorithm in Section~\ref{sec:bate-algorithm} are shown in Figure~\ref{fig:ex-temperature}. The algorithm first constructs the Hasse diagram of the Experiment Structure (Figure~\ref{fig:ex-temperaturea}). The procedure then reduces this diagram to the  Restricted Layout Structure (assuming temperatures are randomised to arrays) as given in Figure~\ref{fig:ex-temperatureb}. The Hasse diagram of the Statistical Model, assuming the Temperature is modelled as a categorical factor, is given in Figure~\ref{fig:ex-temperaturec}. In this example, we assume that the experiment uses nine arrays, each receiving one temperature treatment. This leaves no degrees of freedom for the `Array' factor, which is consequently completely confounded with the `Temperature' treatment factor. Hence, only the sub-sampled measurements from `Reading' can be used for the analysis, which imposes the strong assumption that array-to-array variation is negligibly small compared to the reading-to-reading variation, and the latter therefore represents the major contributor to the residual variance against which the temperature effect is tested.

\begin{figure}
    \centering
    \begin{subfigure}[b]{0.4\textwidth}\centering
    \begin{tikzpicture}[hasse, y=-1.35cm]
      \fac{M}{0,0}{Mean}{}{1,1}
      \fac{D}{0,1}{Temperature}{}{2,1}
      \fac{A}{0,2}{\underline{Array}}{}{9,7}
      \fac{R}{0,3}{\underline{Reading}}{}{823,814}
      \node[cbox, inner sep=4pt, fit=(D)(D-m)(A)(A-m)] (box) {};
      \boxs{box}{9,8}
      \draw[edge] (M.south)--(M.south |- box.north) (D.south)--(A.north) (R.north |- box.south)--(R.north);
      \path (-2.6,0) -- (2.6,0);   
    \end{tikzpicture}
      \caption{}
      \label{fig:ex-temperaturelineara}
    \end{subfigure}
    \hfill
    \begin{subfigure}[b]{0.55\textwidth}\centering
    \begin{tikzpicture}[hasse, y=-1.55cm]
      \fac{M}{0,0}{Mean}{}{1,1}
      \fac{D}{0,1}{Temperature}{}{2,1}
      \fac{A}{0,2.15}{Lack of fit}{}{9,7}
      \fac{R}{-3.7,2.15}{\underline{Pure error}}{}{823,814}
     \node[cbox, inner sep=4pt, fit=(D)(D-m)(A)(A-m)] (box) {};
      \begin{scope}[on background layer]
        \node[draw=hbox, fill=black!7, line width=0.6pt, inner xsep=5pt, inner ysep=9pt,
              fit=(A)(A-m)(R)(R-m) (box.south east)] (res) {};
      \end{scope}
      \boxs{box}{9,8}
      \boxm{res}{823,821}
\draw[edge] (M.south)--(M.south |- box.north)
            (D.south)--(D.south |- res.north);
      \path (-3.1,0) -- (4.8,0);   
    \end{tikzpicture}
      \caption{}
      \label{fig:ex-temperaturelinearb}
    \end{subfigure}
    \caption{Hasse diagrams of the temperature and eye facet example (assuming linear temperature effect): (a) Statistical Model (assuming array is the experimental unit); (b) Statistical Model (assuming reading is the experimental unit). Above each term in the diagram is a label of the form $[x,y]$, where $x$ is the number of levels of the factor in the design and $y$ is the ANOVA-based degrees of freedom. Underneath each term in the diagram is a label of the form $(a,b)$, where $a$ is the number of parameters required to estimate the model term and $b$ is the ANOVA-based degrees of freedom. Random effects are underlined. Dashed box indicates partition of DF into linear model DF and lack of fit DF. Light-grey box shows decomposition of residuals into lack of fit and pure error.}
    \label{fig:ex-temperaturelinear}
\end{figure}
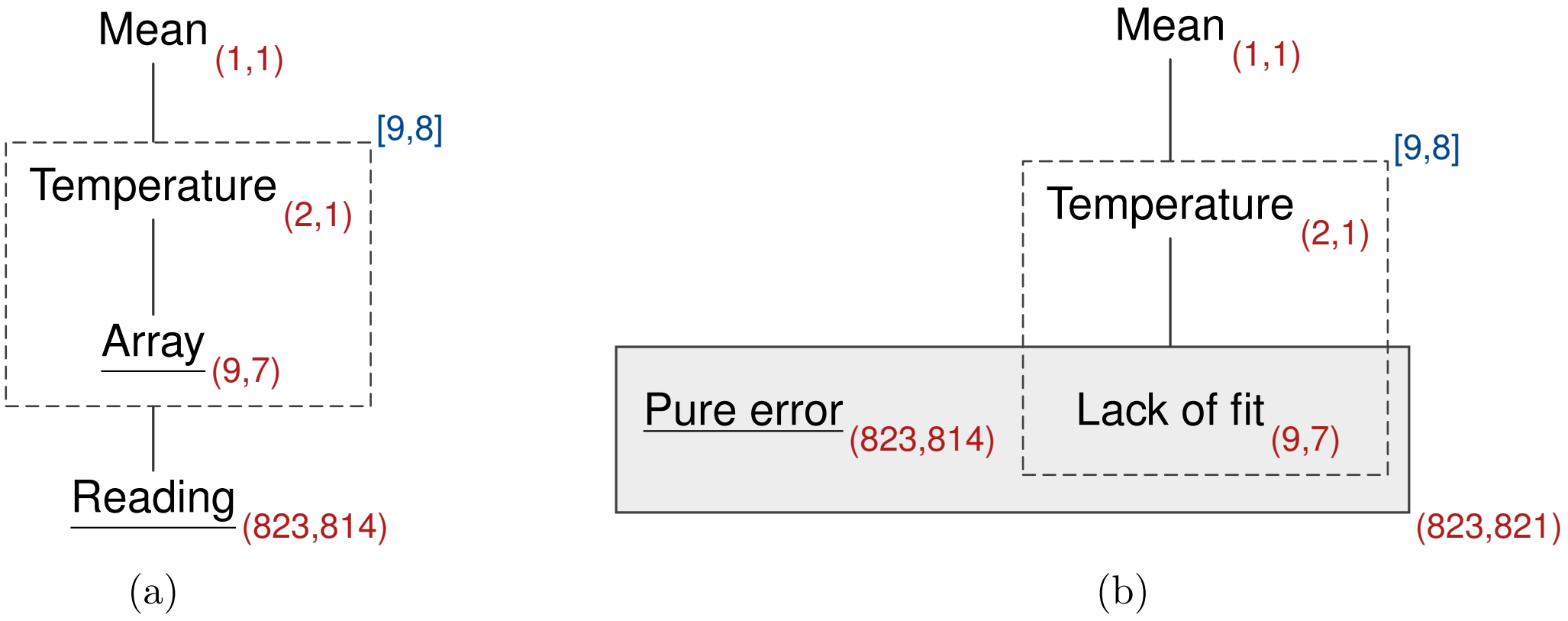

We can refine this analysis by assuming that the effect of temperature on the eye facets is linear. This changes the categorical factor `Temperature' with eight degrees of freedom into a continuous treatment factor with only one degree of freedom. The remaining degrees are then subsumed into the experimental unit. We illustrate two possible scenarios in Figure~\ref{fig:ex-temperaturelinear}. In Figure~\ref{fig:ex-temperaturelineara}, we assume the array as the experimental unit. Note that while the `Array' factor was completely confounded with `Temperature' in the ANOVA-type analysis of Figure~\ref{fig:ex-temperature}, it now receives seven degrees of freedom due to the linearity assumption. This means we can now correctly test the temperature against its experimental unit on seven degrees of freedom.

If we again make the previous assumption that the array variation is negligible and therefore test the temperature effect against the residual variation from the `Reading' factor, we arrive at the diagram in Figure~\ref{fig:ex-temperatureb}. Here, we can now partition the residual degrees of freedom into 814 degrees of pure error and seven degrees to test goodness-of-fit of the linearity assumption. We denote this partition by drawing a box for the residual factor and showing its two constituent components `Lack of fit' and `Pure error' inside. The factor `Temperature' would traditionally be tested against a random term with the full 821 residual degrees of freedom. However, note that~\citep{gilmour2025pure} instead recommend testing against the pure error with 814 DF and the diagram makes these two options explicit. 

\subsection{Example 2 - Chemical process optimisation}
Next, we consider optimising the yield of a chemical process as described in \citet[Example 11.2, P.500]{montgomery2009design}. The effect of reaction temperature and reaction time was assessed using a response surface design, consisting of the four low/high combinations of the factors (factorial points) four axial points and five centrepoints, hence in total 13 experimental results were generated.

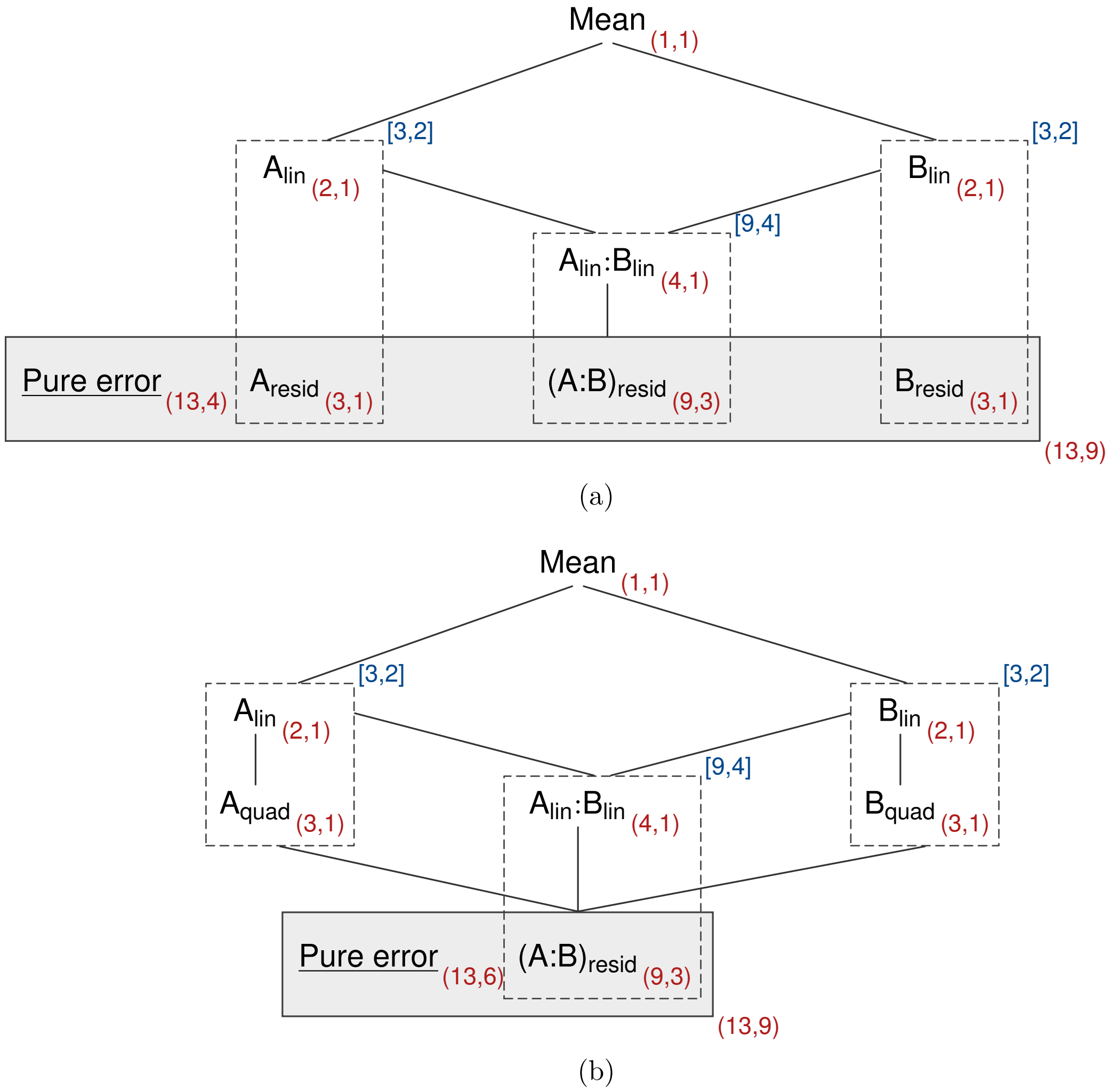
\begin{figure}
    \centering
    \begin{subfigure}[b]{\linewidth}\centering
    \begin{tikzpicture}[hasse]
      \fac{M}{0,-0.6}{Mean}{}{1,1}
      \fac{Al}{-4,1}{A$_\text{lin}$}{}{2,1}
      \fac{Bl}{4,1}{B$_\text{lin}$}{}{2,1}
      \fac{ABl}{0,2}{A$_\text{lin}{:}$B$_\text{lin}$}{}{4,1}
      \fac{R}{-6.4,3.3}{\underline{Pure error}}{}{13,4}
            \node[sdf, text opacity=0] (R-s) at ([xshift=-0.6pt,yshift=-5.2pt]R.north east) {[13,4]};
      \fac{Ar}{-4,3.3}{A$_\text{resid}$}{}{3,1}
      \fac{ABr}{0,3.3}{(A{:}B)$_{\text{resid}}$}{}{9,3}
      \fac{Br}{4,3.3}{B$_\text{resid}$}{}{3,1}
      \node[cbox, inner sep=3pt, fit=(Al)(Al-m)(Ar)(Ar-m)]       (cA)  {};
      \node[cbox, inner sep=3pt, fit=(Bl)(Bl-m)(Br)(Br-m)]       (cB)  {};
      \node[cbox, inner sep=3pt, fit=(ABl)(ABl-m)(ABr)(ABr-m)]   (cAB) {};
      \begin{scope}[on background layer]
        \node[draw=hbox, fill=black!7, line width=0.6pt, inner xsep=4pt, inner ysep=6pt,
              fit=(R)(R-s)(R-m)(Br)(Br-m)(cA.south west)(cB.south east)(cAB.south)] (res) {};
      \end{scope}
      \boxm{res}{13,9}
      \draw[edge] ([xshift=-2pt]M.south)--($(cA.north east)!0.75!(cA.north)$) ([xshift=2pt]M.south)--($(cB.north west)!0.75!(cB.north)$)
                  (cA.east |- Al.center)--([xshift=-13pt]cAB.north)
                  (cB.west |- Bl.center)--([xshift=13pt]cAB.north)
                  (ABl.south)--(ABl.south |- res.north);
      \boxs{cA}{3,2} \boxs{cB}{3,2} \boxs{cAB}{9,4};
      \path (-7.2,0) -- (7.2,0);
    \end{tikzpicture}
    \caption{}
    \label{fig:ex-chemlinear}
    \end{subfigure}

    \vspace{2ex}
    \begin{subfigure}[b]{\linewidth}\centering
    \begin{tikzpicture}[hasse]
      \fac{M}{0,-0.6}{Mean}{}{1,1}
      \fac{Al}{-4,1}{A$_\text{lin}$}{}{2,1}
      \fac{Bl}{4,1}{B$_\text{lin}$}{}{2,1}
      \fac{Aq}{-4,2}{A$_\text{quad}$}{}{3,1}
      \fac{Bq}{4,2}{B$_\text{quad}$}{}{3,1}
      \fac{ABl}{0,2}{A$_\text{lin}{:} $B$_\text{lin}$}{}{4,1}
      \fac{R}{-2.6,3.65}{\underline{Pure error}}{}{13,6}
      \node[sdf, text opacity=0] (R-s) at ([xshift=-0.6pt,yshift=-5.2pt]R.north east) {[13,6]};
      \fac{ABr}{0,3.65}{(A{:}B)$_{\text{resid}}$}{}{9,3}   
      \node[cbox, inner sep=3pt, fit=(Al)(Al-m)(Aq)(Aq-m)]       (cA)  {};
      \node[cbox, inner sep=3pt, fit=(Bl)(Bl-m)(Bq)(Bq-m)]       (cB)  {};
      \node[cbox, inner sep=3pt, fit=(ABl)(ABl-m)(ABr)(ABr-m)]   (cAB) {};
            \begin{scope}[on background layer]
        \node[draw=hbox, fill=black!7, line width=0.6pt, inner xsep=4pt, inner ysep=6pt,
              fit=(R)(R-s)(R-m)(ABr)(ABr-m)(cAB.south east)] (res) {};
      \end{scope}
      \boxm{res}{13,9}
      \coordinate (j) at (ABl.south |- res.north);
      \draw[edge] ([xshift=-2pt]M.south)--($(cA.north east)!0.75!(cA.north)$) ([xshift=2pt]M.south)--($(cB.north west)!0.75!(cB.north)$)
                  (Al.south)--(Aq.north) (Bl.south)--(Bq.north)
                  (cA.east |- Al.center)--([xshift=-3pt]cAB.north)
                  (cB.west |- Bl.center)--([xshift=3pt]cAB.north)
                  (cA.south)--(j) (cB.south)--(j) (ABl.south)--(j);
      \boxs{cA}{3,2} \boxs{cB}{3,2} \boxs{cAB}{9,4}
      \path (-5.4,0) -- (5.4,0);
    \end{tikzpicture}
    \caption{}
    \label{fig:ex-chemquad}
    \end{subfigure}
    \caption{Hasse diagram of the Statistical Model for the chemical process optimisation experiment: (a) assuming only linear effects and linear-by-linear interactions; (b) assuming linear and quadratic effects but only linear-by-linear two-way interactions. Underneath each term in the diagram is a label of the form $(a,b)$, where $a$ is the number of parameters required to estimate the model term and $b$ is the ANOVA-based degrees of freedom. Random effects are underlined. Dashed box indicates partition of DF into linear/quadratic model DF and lack of fit DF. Light-grey box shows decomposition of residuals into lack of fit and pure error.}
    \label{fig:ex-chem}
\end{figure}

We consider two options for a response surface model to analyse these data: first, we assume a first-order model with interactions. It contains the two linear effects of temperature and pressure and their interaction. This results in the Hasse diagram of the Statistical Model shown in Figure~\ref{fig:ex-chemlinear}.

If the researcher notices there is evidence of curvature, this model can be extended to a second-order model by including pure-quadratic terms for the two treatment factors. The Hasse diagram of the Statistical Model is given in Figure~\ref{fig:ex-chemquad}. Note the linear components are included in the diagram to (i) highlight that the linear component is still required if the model is to satisfy marginality and (ii) to allow introducing the linear-by-linear two-way interaction without interactions of any higher-order terms.

\subsection{Example 3 -- Split-plot design}
To highlight a more complex experiment involving covariates, consider the following split-plot example. An experiment was performed to assess the effect of a drug and diet on animal appetite. The factorial Treatment Structure consists of two factors: Diet (2 levels: Low fat and High fat) and Drug (3 levels: Placebo, Drug 1 and Drug 2). We apply each drug-diet combination randomly to four mice, yielding an experiment size of 24 mice in total. Mice are housed in groups of three mice each in eight cages. We administer drugs subcutaneously at the beginning of each experiment, with each drug randomly assigned to one mouse per cage. In contrast, we feed all mice in the same cage with the same diet. The cage is thus the experimental unit for the `Diet' factor, resulting in a split-plot design with `Cage' as whole-plot factor.

\begin{figure}
    \centering
    \begin{subfigure}[b]{0.48\textwidth}\centering
    \begin{tikzpicture}[hasse]
      \fac{M}{0.5,-0.5}{Mean}{1,1}{}
      \fac{Diet}{-1.5,1}{Diet}{2,1}{}
      \fac{Drug}{2.5,1}{Drug}{3,2}{}
      \fac{Cage}{-1.5,2.35}{Cage=Order}{8,6}{}
      \fac{DietDrug}{2.5,2.35}{Diet$\wedge$Drug}{6(6),2}{}
      \fac{R}{0.5,3.8}{\underline{Mouse=Cage$\wedge$Drug=BW}}{24(24),12}{}
      \draw[edge] ([xshift=-4pt]M.south)--([xshift=-1pt]Diet.north)
                  ([xshift=4pt]M.south)--([xshift=-4pt]Drug.north)
                  (Diet.south)--(Cage.north)
                  ([xshift=4pt]Diet.south)--([xshift=-6pt]DietDrug.north)
                  (Drug.south)--(DietDrug.north)
                  ([xshift=10pt]Cage.south)--([xshift=-12pt]R.north)
                  ([xshift=-6pt]DietDrug.south)--([xshift=12pt]R.north);
    \end{tikzpicture}
      \caption{}
      \label{fig:drugdiet-a}
    \end{subfigure}\hfill
    \begin{subfigure}[b]{0.475\textwidth}\centering
    \begin{tikzpicture}[hasse]
      \fac{M}{0,-0.5}{Mean}{}{1,1}
      \fac{Order}{-3.05,1}{Order$_\text{lin}$}{}{2,1}
      \fac{Diet}{-1.2,1}{Diet}{}{2,1}
      \fac{Drug}{0.85,1}{Drug}{}{3,2}
      \fac{BW}{2.75,1}{BW$_\text{lin}$}{}{2,1}
      \fac{Cage}{-3.05,2.35}{\underline{Cage}}{}{8,5}
      \fac{DietDrug}{-0.1,2.35}{Diet{:}Drug}{}{6,2}
      \fac{R}{-0.1,3.95}{\underline{Mouse}}{}{24,11}
      \draw[edge] ([xshift=-8pt]M.south)--([xshift=-6pt]Order.north)
                  ([xshift=-3pt]M.south)--([xshift=3pt]Diet.north)
                  ([xshift=3pt]M.south)--([xshift=-3pt]Drug.north)
                  ([xshift=8pt]M.south)--([xshift=-6pt]BW.north)
                  (Order.south)--(Cage.north)
                  ([xshift=-3pt]Diet.south)--([xshift=4pt]Cage.north)
                  ([xshift=3pt]Diet.south)--([xshift=-4pt]DietDrug.north)
                  ([xshift=-3pt]Drug.south)--([xshift=4pt]DietDrug.north)
                  ([xshift=8pt]Cage.south)--([xshift=-12pt]R.north)
                  (DietDrug.south)--(R.north)
                  ([xshift=-1pt]BW.south)--([xshift=12pt]R.north);
    \end{tikzpicture}
      \caption{}
      \label{fig:drugdiet-b}
    \end{subfigure}
    \caption{Hasse diagrams of the split-plot animal diet experiment with two covariates: (a) Experiment Structure; (b) Statistical Model assuming two linear covariate models. Above each term in the diagram is a label either of the form $[x,y]$ or $[x(z),y]$, where $x$ is the number of levels of the factor in the design, $z$ is the maximum possible number of levels (obtained by multiplying together the numbers of levels of the
factors defining the generalised factor) and $y$ is the ANOVA-based degrees of freedom. Underneath each term in the diagram is a label of the form $(a,b)$, where $a$ is the number of parameters required to estimate the model term and $b$ is the ANOVA-based degrees of freedom. Random effects are underlined. }
    \label{fig:drugdiet}
\end{figure}
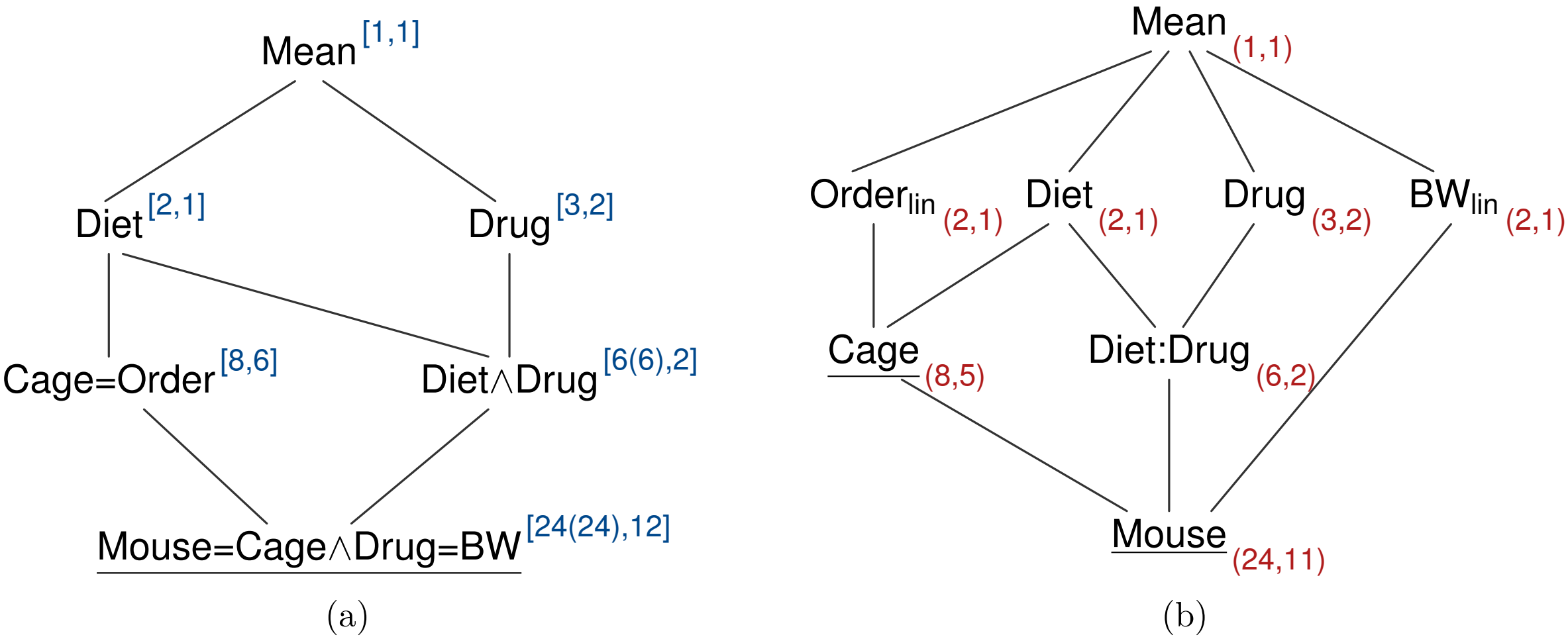

We additionally record two covariates at the beginning of the study: animal body weight as a between-animal covariate (effectively a categorical factor `BW' at 24 'levels'), and the order of cleaning as a between-cage covariate (effectively a categorical factor `Order' at 8 `levels') to account for the potential stress the animals experience during fixed-order cleaning of the cages throughout the experiment. The resulting Hasse diagram of the Experiment Structure is given in Figure~\ref{fig:drugdiet-a}. Importantly, without further assumptions on how the covariates are modelled, both covariate factors are completely confounded with their associated categorical unit factor nested directly below them. Specifically, with one disturbance parameter per cage, the effect of the cleaning order is completely confounded with the between-cage variation. Similarly, the effect of body weight is completely confounded with the between-mouse variation.

If we additionally assume that both covariates enter the model used for the analysis with only linear terms, we resolve the two confoundings and again reduce the number of degrees of freedom required for each covariate from six to one for the `Order' factor and from twelve to one for factor `BW' as shown in Figure~\ref{fig:drugdiet-b}.

Importantly, the degrees of freedom gained by these two modeling assumptions are added to the next-lower random factor in the diagram. The five degrees of freedom from `Order' are now associated with `Cage' (in `Diet') and the eleven degrees of freedom from `BW' are now added to the `Mouse' factor. In other words, the `Order' covariate adjusts the mean value for each cage, leaving five degrees of freedom to estimate between-cage variation (adjusted for cleaning disturbance effects). Meanwhile, `BW' adjusts the measurement for each mouse by regressing it with the animal's initial body weight, leaving eleven degrees of freedom to estimate the between-mouse variability adjusted for body weight, which here also provides the residual variance.

As before, this diagram immediately suggests a linear model for the analysis of the experimental data. Let $i=1,2$ index the diet, $j=1,2,3$ the drug, and $(i,k)$ with $k=1,\dots,4$ the cage. Then the model is

\begin{equation*}
  y_{ijk} = \mu \;+\; \underbrace{\alpha_i + \beta_j + (\alpha\beta)_{ij}}_{\text{factorial treatment}} 
  \;+\; \underbrace{(\gamma_0 + \gamma_1\cdot o_{ik})}_{\text{order adj.}} \;+\; \underbrace{c_{ik}}_{\text{cage}} 
  \;+\; \underbrace{(\delta_0 + \delta_1\cdot bw_{ijk})}_{\text{bw adj.}} \;+\; \underbrace{m_{ijk}}_{\text{between-mouse}}\;,
\end{equation*}
where $c_{ik}$ and $m_{ijk}$ are random effects, $\gamma_0,\delta_0$ are intercepts for covariate adjustments and $\gamma_1,\delta_1$ are associated slopes. The covariates are $o_{ik}$ for the cleaning disturbance of the $k$th cage in the $i$th diet, and $bw_{ijk}$ for the body weight of the (unique) mouse in cage $k$ receiving diet $i$ and drug $j$.

\section{Discussion}
\label{sec:discussion}

This paper extends the use of Hasse diagrams from representing the experimental design structure to representing the statistical model chosen for the analysis. The extension accommodates categorical factors, continuous treatment factor terms, polynomial terms, and covariates, while preserving the structural relationships induced by the experimental design and randomisation.

The main advantage of the framework is not that it replaces model fitting or inferential calculations, but that it makes modelling decisions more explicit. By showing how alternative representations of a factor (categorical vs. continuous) alter the required parameter count, residual strata, and nominal degrees of freedom, the diagram provides a transparent bridge between design structure and final analysis. We therefore view Hasse diagrams of the Statistical Model as a practical aid to statistical reasoning, model communication, and teaching in multi-stratum experimental settings.

A key advantage of the approach is that it makes the consequences of modelling assumptions explicit. When a factor is treated as linear or quadratic rather than categorical, the reduction in fitted parameters and the redistribution of degrees of freedom become immediately visible. The examples show that this can clarify the choice of error term, distinguish pure error from lack of fit, and reveal how covariate adjustment affects the remaining random variation. In this sense, the diagrams are not only descriptive, but also practical tools for model formulation and interpretation.

The framework should also help reduce common analytical errors in complex experiments, such as misidentifying the experimental unit, overlooking blocking or split-plot structure, or failing to recognise confounding. At the same time, it does not replace statistical judgement: the choice of functional form for continuous terms must still be justified scientifically and statistically. Its value lies in making those choices transparent and in providing a structured route from experimental design to an appropriate final model.

The proposed diagrams are intended to clarify the model structure, identify plausible error strata, and show how modelling assumptions affect parameterisation. They do not, by themselves, determine a unique inferential procedure in all settings. In balanced orthogonal designs, the diagram aligns closely with classical ANOVA reasoning. In more general mixed-model settings, however, denominator degrees of freedom, variance-component estimation, and hypothesis-testing details remain dependent on the fitted model and software implementation. The role of the diagram is therefore to guide specification and interpretation, rather than to replace formal estimation and inference.

The examples in Section~\ref{sec:examples} illustrate the proposed framework, where the resulting diagrams reproduce model structures that would ordinarily be derived by conventional design-based reasoning. Their purpose is to demonstrate that the graphical construction recovers familiar models for blocked, repeated-measures, response-surface, and split-plot settings while making the consequences of alternative modelling assumptions visually explicit.

\section{Conclusion}
\label{sec:conclusion}

This paper extends the use of Hasse diagrams from visualising the experimental design structure to visualising the statistical model. The proposed framework accommodates categorical factors, continuous treatment effects, polynomial terms, and covariates, while preserving the nesting and crossing relationships implied by the design and its randomisation. By distinguishing structural degrees of freedom from model-based degrees of freedom, it makes clear how modelling assumptions affect parameterisation, testing, and residual variation.

The examples show that this is more than a graphical refinement. The extended diagrams help identify experimental units, clarify confounding, represent multistratum variance structure, and distinguish pure error from lack-of-fit where appropriate. In doing so, they provide a transparent and practically useful route from complex experimental design to an appropriate final model for analysis. Overall, this work broadens the relevance of Hasse diagrams and reinforces their value as a tool for both statistical reasoning and scientific communication.

\bibliographystyle{plainnat}
\bibliography{references}

\end{document}